\pdfoutput=1
\documentclass[reqno,12pt]{amsart}

\usepackage[margin=0.97in]{geometry}
\usepackage{amsmath,amssymb,amsthm,mathtools}
\usepackage[dvipsnames]{xcolor}
\usepackage[normalem]{ulem}
\usepackage{cancel}
\usepackage{enumitem}
\usepackage{tikz}
\usepackage{graphicx}
\colorlet{LinkBlue}{MidnightBlue!99!black}
\usepackage[colorlinks=true,linkcolor=LinkBlue,citecolor=LinkBlue,urlcolor=LinkBlue,hypertexnames=false]{hyperref}
\usepackage{aliascnt}
\usepackage[nameinlink,noabbrev]{cleveref}
\usepackage{autonum}
\usepackage[framemethod=tikz]{mdframed}
\numberwithin{equation}{section}

\colorlet{stylecolor}{RoyalBlue}
\colorlet{assigncolor}{Brown}
\definecolor{assumptioncolor}{RGB}{0,100,0} %

\makeatletter
\patchcmd{\@maketitle}{\global\topskip42\p@}{\global\topskip14\p@}{}{}
\patchcmd{\@maketitle}{\dimen@34\p@}{\dimen@16\p@}{}{}
\makeatother

\newcommand{\R}{\mathbb{R}}
\newcommand{\Z}{\mathbb{Z}}
\newcommand{\N}{\mathbb{N}}
\newcommand{\C}{\mathbb{C}}
\newcommand{\Q}{\mathbb{Q}}
\newcommand{\tpsi}{\widetilde{\psi}}
\newcommand{\lr}[1]{\left\langle #1 \right\rangle}
\newcommand{\defeq}{\stackrel{\mathrm{def}}{=}}
\newcommand{\rar}{\xrightarrow[\;R\to\infty\;]{}} %
\newcommand{\1}{\mathbf{1}}
\newcommand{\Tr}{\operatorname{Tr}}

\newcommand{\Det}{\operatorname{Det}}

\newcommand{\supp}{\operatorname{supp}}

\newcommand{\dist}{\operatorname{d}}

\newcommand{\w}{\omega}
\newcommand{\te}{\theta}
\newcommand{\p}{\partial}
\newcommand{\I}{\mathcal{I}}
\newcommand{\Ad}{\operatorname{Ad}}

\newcommand{\II}{\I} %
\renewcommand{\AA}{\mathcal{A}} %
\newcommand{\Al}{\AA_\ell} %
\newcommand{\Af}{\AA_{\mathrm{f}}} 
\newcommand{\AnX}{\widetilde{\AA}_X} %
\newcommand{\Any}{\widetilde{\AA}_y} %
\newcommand{\Anz}{\widetilde{\AA}_z} %
\newcommand{\AnY}{\widetilde{\AA}_Y} %
\newcommand{\BB}{\mathcal{B}} %
\newcommand{\HH}{\mathcal{H}} %
\newcommand{\tQ}{\widetilde{Q}}
\newcommand{\tA}{\tilde A}
\newcommand{\EE}{\mathcal{E}} %
\newcommand{\DD}{\mathcal{D}} %
\renewcommand{\SS}{\mathcal{S}} %
\newcommand{\epsi}{\varepsilon}
\newcommand{\hf}{\widehat{f}}
\newcommand{\hkappa}{\widehat{\kappa}}
\newcommand{\hu}{\widehat{u}}
\newcommand{\hg}{\widehat{g}}

\newcommand{\ket}[1]{\lvert #1\rangle}
\newcommand{\bra}[1]{\langle #1\rvert}

\newenvironment{equations}{\begin{equation}\begin{gathered}}{\end{gathered}\end{equation}\ignorespacesafterend}

\newtheoremstyle{chen}%
  {6pt}{6pt}%
  {\normalfont}%
  {0pt}%
  {\sffamily\bfseries\color{stylecolor}}%
  {}%
  {\newline}%
  {\thmname{#1}\thmnumber{ #2}\thmnote{: #3}}

\newtheoremstyle{chenbrown}%
  {6pt}{6pt}{\normalfont}{0pt}
  {\sffamily\bfseries\color{assigncolor}}{}{\newline}
  {\thmname{#1}\thmnumber{ #2}\thmnote{: #3}}

\newtheoremstyle{chengreen}%
  {6pt}{6pt}{\normalfont}{0pt}
  {\sffamily\bfseries\color{assumptioncolor}}{}{\newline}
  {\thmname{#1}\thmnumber{ #2}\thmnote{: #3}}

\theoremstyle{chen}
\newtheorem{theorem}{Theorem}
\newtheorem{lemma}{Lemma}[section]
\newaliascnt{corollary}{lemma}
\newtheorem{corollary}[corollary]{Corollary}
\aliascntresetthe{corollary}
\newaliascnt{proposition}{lemma}
\newtheorem{proposition}[proposition]{Proposition}
\aliascntresetthe{proposition}
\newtheorem{conjecture}{Conjecture}
\theoremstyle{chenbrown}
\newaliascnt{definition}{lemma}
\newtheorem{definition}[definition]{Definition}
\aliascntresetthe{definition}
\newaliascnt{remark}{lemma}

\aliascntresetthe{remark}
\theoremstyle{chengreen}
\newtheorem{assumption}{Assumption}

\crefname{theorem}{theorem}{theorems}
\Crefname{theorem}{Theorem}{Theorems}
\crefname{lemma}{lemma}{lemmas}
\Crefname{lemma}{Lemma}{Lemmas}
\crefname{corollary}{corollary}{corollaries}
\Crefname{corollary}{Corollary}{Corollaries}
\crefname{proposition}{proposition}{propositions}
\Crefname{proposition}{Proposition}{Propositions}
\crefname{conjecture}{conjecture}{conjectures}
\Crefname{conjecture}{Conjecture}{Conjectures}
\crefname{assumption}{assumption}{assumptions}
\Crefname{assumption}{Assumption}{Assumptions}
\crefname{definition}{definition}{definitions}
\Crefname{definition}{Definition}{Definitions}
\crefname{remark}{remark}{remarks}
\Crefname{remark}{Remark}{Remarks}
\crefname{equation}{equation}{equations}
\Crefname{equation}{Equation}{Equations}

\mdfsetup{
  linecolor=stylecolor,
  linewidth=1pt,
  roundcorner=6pt,
  backgroundcolor=stylecolor!15!white,
  innertopmargin=6pt,
  innerbottommargin=6pt,
  skipabove=8pt,
  skipbelow=8pt,
  needspace=7\baselineskip,
}
\surroundwithmdframed{theorem}
\surroundwithmdframed{lemma}
\surroundwithmdframed{corollary}
\surroundwithmdframed{proposition}
\surroundwithmdframed{conjecture}
\surroundwithmdframed[linecolor=assigncolor,backgroundcolor=assigncolor!15!white]{definition}
\surroundwithmdframed[linecolor=assigncolor,backgroundcolor=assigncolor!15!white]{remark}
\surroundwithmdframed[linecolor=assumptioncolor,backgroundcolor=assumptioncolor!15!white]{assumption}

\title{Fractional Hall conductance in quantum spin systems}
\author{Alexis Drouot}
\address{Department of Mathematics, University of Washington, Seattle, WA 98195, USA, and
Centre de Physique Th\'eorique, Aix-Marseille Universit\'e, Marseille, France}
\email{adrouot@uw.edu}

\begin{document}

\maketitle

\begin{abstract} We prove that the Hall conductance of a gapped charge-conserving quantum spin system on $\Z^2$ is a fraction. Our proof assumes that the ground state has finite anyonic type in the sense of Kitaev: only finitely many (classes of) quantum states locally, but not globally, agree with the ground state in the bulk. It relies on a many-body analogue of the index of a pair of projections due to Bachmann--Shapiro--Tauber and on repeated Laughlin flux insertions, analyzed within a quantum spin framework developed in work of Kapustin--Sopenko.    
\end{abstract}

\section{Introduction}

The quantum Hall effect is a landmark of quantum mechanics. It establishes that in a two-dimensional material with negligible electron-electron interactions, the conductance of the transverse current induced by a horizontal electric field and a vertical magnetic field (through the Lorentz force) is an integer multiple of the physical constant $e^2/h$ -- unlike in the classical case, where it can take a continuum of values. The experimental discovery of this quantization phenomenon in 1980 \cite{KDP80} and its theoretical explanation \cite{L81,TKNN82} sit among the advances that have confirmed the validity of quantum mechanics. 

A few years afterwards, some experiments returned a fractional multiple of $e^2/h$ for the Hall conductance \cite{TSG82}. These provided concrete examples where quantum interactions induce new physics. This gave rise to a new type of particles  with fractional charge and statistics: anyons \cite{L83,ASW84}. Mathematically, anyons are quantum states that locally (but not necessarily globally) agree with the ground state in the bulk \cite{Kit06}.

In this note, we study the Hall effect for gapped, charge-conserving quantum spin systems on $\Z^2$. We assume that the ground state has finite anyonic type in the sense of Kitaev \cite{Kit06}: finitely many (classes of) pure states locally, but not globally, agree with the ground state in the bulk. Our main result states that the Hall conductance of such systems is fractionally quantized. 

We rely on a recently developed notion, the index of a pair of pure quantum states \cite{BST25}. This integer is a many-body surrogate for the index of a pair of projections introduced in \cite{ASS94}. In our setup, it takes the form of the average charge created by a local excitation of the ground state. Using the analytic framework developed in \cite{KS20,KS22}, we write the Kubo formula as the average charge created by Laughlin's flux insertion \cite{L81} -- which is non-local. In the absence of anyons, this insertion is equivalent, on the ground state, to the action of a local unitary. By \cite{BST25}, the Hall conductance is then an integer. For finite-type anyons, multiple insertions of the Laughlin flux show rationality of the Hall conductance. Our approach relies solely on locality in quantum spin systems. 

\subsection{Quantum spin systems}\label{sec:spins} Here we briefly review the language of quantum spin systems in infinite volume. We postpone all rigorous statements and constructions to \Cref{sec:material}. A charge-conserving quantum spin system on $\Z^2$ is a triple $(\AA,Q,H)$ with the following properties:
\begin{itemize}
    \item $\AA$ is the $C^*$-algebra made of limits of observables acting on finitely many spins in $\Z^2$.
    \item $Q$ is the charge: it is a formal sum of the form
    \begin{equation}\label{eq:Q}
        Q = \sum_{x \in \Z^2} q_x,
    \end{equation}
    where each $q_x$ is a selfadjoint observable acting on spin $x$ only and has spectrum in $\{-1,0,1\}$, so $\| q_x \| \leq 1$.
    \item $H$ is the Hamiltonian: it is a formal sum 
    \begin{equation}
        H = \sum_{x \in \Z^2} h_x, 
    \end{equation}
    where each $h_x$ is a selfadjoint observable acting only on immediately neighboring spins; $\| h_x \| \leq 1$; and $h_x$ commutes with $Q$. 
\end{itemize}

This work extends to charges with (bounded) integer spectrum and Hamiltonians with less decay; we chose to work here with the simpler setting above.

\subsection{Quantum states and anyons} A state of a quantum spin system described by the $C^*$-algebra $\AA$ is a positive, normalized linear form $\w$ on $\AA$. The expectation of $\w$ at the observable $A \in \AA$ is the value $\w(A)$.

A quantum state is called pure if it cannot be written as a convex combination of quantum states. For instance, gapped ground states of quantum spin systems are always pure. For $S$ finite, $\AA_S$ canonically identifies with $\BB(\HH_S)$; under this identification, pure quantum states are precisely those that are wavefunctions, i.e. of the form $\w(A) = \bra{\psi} A \ket{\psi}$. 

\begin{definition}\label{def:agree} Two pure states $\w$ and $\psi$ locally agree in the bulk if for every $r, N$, there exists $C_N$ such that 
    \begin{equation}
        \supp(A) \subset B_r(x) \quad \Rightarrow \quad |\w(A) - \psi(A)| \leq C_N \| A \| \lr{x}^{-N}.
    \end{equation}
\end{definition}

Below we denote by $\Al$ the algebra of observables that have good approximations by finite-support observables; see \Cref{sec:Cstar} for precise definitions. If $V \in \Al$ is a unitary map, then the quantum state $\w \circ \Ad_V$, defined by
\begin{equation}
    \w \circ \Ad_V(A) = \w(V A V^*), \qquad A \in \AA
\end{equation}
locally agrees with $\w$ in the bulk. In general, local agreement does not imply global agreement; the anyonic type of $\w$ counts how many states have this property. Let $\EE(\w)$ be the set of pure states that locally agree with $\omega$ in the bulk in the sense of \Cref{def:agree}. For $\psi, \psi' \in \EE(\w)$, we write $\psi\sim\psi'$ if $\psi' = \psi \circ \Ad_V$ for some unitary $V \in \Al$.

\begin{definition}\label{def:anyons} Let $\w$ be a pure quantum state. The anyonic type $p(\w) \in \N \cup \{ +\infty\}$ of $\w$ is the cardinality of $\EE(\w) / \sim$. We say that:
    \begin{itemize}
        \item $\omega$ has \emph{no anyons} if $p(\w) = 1$;
        \item $\w$ has finite anyonic type if $p(\w) < \infty$.
    \end{itemize}
\end{definition}

In particular, if $\w$ has no anyons, then local and global indistinguishability from $\w$ are equivalent. In the anyonic case $p(\w) > 1$, there are pure quantum states $\psi$ that cannot be distinguished from $\w$ using measurements on finitely many spins in the bulk, but that can be distinguished from $\w$ using a measurement that involves a large number of spins. It is expected that gapped ground states of quantum spin systems over $\Z^2$ have finite anyonic type. 

\subsection{Hall conductance: the main result} In the rest of the paper, we will assume:

\begin{assumption}\label{ass:gap}  $H$ has a gapped ground state. That is, there is a quantum state $\w$ and $\delta > 0$ such that:
\begin{equation}
    \omega\big(A^*[H,A]\big)\ge\delta\,\big(\omega(A^*A)-|\omega(A)|^2\big), \qquad A \in \Al
\end{equation}
\end{assumption}

In finite volume, this corresponds to $H$ having a simple, lowest eigenvalue $E$ and all other eigenvalues at least $E+\delta$.
In infinite volume, one can similarly connect quantum states, spectrum and wavefunctions via the GNS representation -- see for instance \cite[\S5.3]{BR97}.

We now define the Hall conductance of a quantum spin system on $\Z^2$ using a filter function $\kappa \in L^1(\R)$ introduced in \cite{HW05} and revisited in \cite{BMNS12}. Specifically, $\kappa$ is real, odd, integrable, decays faster than any polynomial, and satisfies
\begin{equation}\label{eq:kappa}
  \hkappa(\xi) \defeq \int_\R \kappa(t)e^{it\xi}\,dt=\frac{1}{i\xi}\qquad\text{for }|\xi|\ge\delta/2.
\end{equation}

For $A \in \Al$, we then define
\begin{equation}\label{eq:filter}
    \II(A)\defeq\int_\R \kappa(t)\tau_t^H(A)\,dt, \qquad \tA = A - \II(i[H,A]).
\end{equation}
In \eqref{eq:filter}, $\tau_t^H(A)$ is the Heisenberg evolution of $A$: the solution to the ODE
\begin{equation}
    \dfrac{d}{dt} \tau_t^{H}(A) = i[H,\tau_t^H(A)], \qquad \tau_0^{H}(A) = A.
\end{equation}
By the Lieb--Robinson bounds \cite{LR72,NS06}, $\tA \in \Al$; see \cite[App.~F]{KS22}. Moreover, we can think of $\tA$ as a block-by-block version of $A$ with respect to a ground versus excited states decomposition. Specifically, if $\ket{\psi}$ is the wavefunction representing the ground state $\w$ of $H$ in the GNS representation and $P = \ket{\psi} \bra{\psi}$, then  
\begin{equation}\label{eq:block}
    \tA = PA P+X
\end{equation}
for some operator $X$ acting on $\C \ket{\psi}^\perp$.

The definition \eqref{eq:filter} extends to formal sums of the form \eqref{eq:Q} by considering its action termwise. The result is also a formal sum, with terms indexed by spins $x \in \Z^2$ and localized near $x$. We then define 
\begin{equation}
    \tQ_1 = Q_1 - \II(i[H,Q_1]), \qquad Q_1 = \sum_{x_1 > 0} q_x
\end{equation}
and $\tQ_2$ analogously.

We use the notation $[\tQ_1,\tQ_2]$ to denote an observable in $\AA$ that, formally speaking, is the commutator between the chains $\tQ_1$ and $\tQ_2$. For the precise definition, see \Cref{sec:hallcond} -- here we simply mention that expanding $\tQ_1$ and $\tQ_2$ termwise does not give an absolutely convergent sum.  

\begin{definition}[Hall conductance]\label{def:hall}
The Hall conductance of $\omega$ is
\begin{equation}\label{eq:hall}
    c(\w) \defeq\omega\big([\tQ_1,\tQ_2]\big).
\end{equation}
\end{definition}

The formula \eqref{eq:hall} is the quantum spin analogue of the standard Kubo formula for single particle systems on $\ell^2(\Z^2)$ \cite{ASS94b,EGS05}:
\begin{equation}
    c(P) = \Tr([P \Lambda_1P,P \Lambda_2P]), \qquad \Lambda_k = \1_{x_k >0},
\end{equation}
where $P$ is a projection. Indeed, with $\ket{\psi}$ the wavefunction representing $\w$ in the GNS representation and $P = \ket{\psi} \bra{\psi}$, \eqref{eq:block} reads $\tQ_k = PQ_k P+X_k$ for some operator $X_k$ acting on $\C \ket{\psi}^\perp$. In particular, 
\begin{equations}
    [\tQ_1,\tQ_2] = [PQ_1 P,PQ_2P] + [X_1,X_2], 
    \\ 
    \w([\tQ_1,\tQ_2]) = \Tr(P[PQ_1P,PQ_2P]) + \Tr(P[X_1,X_2]) = \Tr([PQ_1P,PQ_2P]).
\end{equations}

We are ready for our main result. It adds to the list of works that explain the famous plateaux for the Hall conductance observed in quantum experiments \cite{KDP80,TSG82}. 

\begin{theorem} Assume that $H$ has a gapped ground state $\w$. Then
    \begin{enumerate}[label=(\alph*), ref=\thetheorem(\alph*)]
        \item\label[theorem]{thm:main} If $\w$ has no anyons, $2\pi i \cdot c(\w) \in \Z$.
        \item\label[theorem]{thm:fractional} If $\w$ has finite anyonic type, $2\pi i \cdot c(\w) \in \Q$, with denominator at most $p(\w)$.
    \end{enumerate}
\end{theorem}

Rigorous proofs of $2\pi i\, c(\w) \in \Z$ for quantum spin systems already appeared in earlier works: see \cite{HM15, BBDF18,BBDF20a,BBDF20b,BBDF21} for large tori and a unique ground state; and \cite{KS20,KS22,BST25} in infinite volume. As for fractional quantization, the closest work is \cite{BCFO25}. It requires an approximate Haag duality in the sense of \cite{Oga22}; our assumptions here appear more accessible. 

\subsection{Proof structure and relation to other works} The first proof of quantization of the Hall conductance goes back to Hastings--Michalakis \cite{HM15}. There, the authors assume that the system takes place on a large box with periodic boundary conditions. The Hall conductance is expressed as a Berry-like curvature and uniqueness of the ground state plays the role of our no-anyon assumption. Different works have since used different anyonic conditions and different Hall conductance formulations \cite{HM15,GMP17,BBDF18,BBDF20a,BBDF20b,KS20,BBDF21,BCFO25,BST25,BSSW26}. For instance, Kapustin--Sopenko \cite{KS20} work with the Kubo formula definition \eqref{eq:hall} and require invertibility of the ground state $\w$, i.e. that $\w$ is a gap-preserving deformation of a product state after suitable stacking.    

Our anyon definition goes back to Kitaev's seminal paper \cite{Kit06}. It is expressed in terms of excitations localized near the origin rather than in cones, and does not need representation or category theory, nor Haag duality, unlike other works \cite{Naa11,FN15,Oga22,BCFO25}. This simpler formulation however does not enable us to recover information beyond fractionality of the Hall conductance, such as anyon exchange statistics; see the discussion below. 

We show that the state $\psi$ obtained by exciting the ground state $\w$ through Laughlin's flux insertion \cite{L81} is locally indistinguishable in the bulk from $\w$. In the non-anyonic case, it is then equal to a local excitation of $\w$: $\psi = \w \circ \Ad_U$ for some $U \in \Al$. We then express the Hall conductance as the created charge: formally,
\begin{equation}
    -2\pi i c(\w) = \psi(Q) - \w(Q) = \w(U [Q,U^*]).
\end{equation}
This quantity is reminiscent of the index of a pair of projections \cite{ASS94}. In the many-body setup, \cite{BST25} have shown that it is an integer. We provide here an alternative proof of this result. We express their index as the average charge created by the excitation. We justify that the underlying probability is a point mass; therefore, the created charge is almost surely constant, and because charges have integer spectrum, the index is an integer.

Bachmann--Shapiro--Tauber \cite[Remark~3.33]{BST25} suggested that in the finite-anyonic case, multiple insertions of the Laughlin flux should show $2\pi i\, c(\w) \in \Q$, as in e.g. \cite{BCFO25,BSSW26}. However, their index-theoretic definition of the Hall conductance makes it manifestly an integer. Starting instead from the definition of $c(\w)$ as the Kubo formula \eqref{eq:hall}, we show that the state $\tpsi$ obtained from $\w$ after inserting Laughlin's flux some $\ell$ times is now a local excitation of $\w$: $\tpsi = \w \circ \Ad_U$ for some $U \in \Al$. The created charge is $-2\pi i \ell$ times $c(\w)$, and \cite{BST25} yields $2\pi i c(\w) \in \mathbb{Q}$. 

Our anyonic condition \Cref{def:anyons} is not quantitative: we are not requiring any control on the unitary $U$ relating a state $\psi$ locally agreeing with $\w$ in the bulk. This sits in contrast with the invertibility condition used in \cite{KS20}, where the authors are able to prove $2\pi i\, c(\w) \in 2\Z$ if $p(\w)=1$ using, among other things, that a Laughlin flux insertion at $x$ is equivalent to a (controlled) excitation of the ground state at $x$. Establishing $2\pi i\, c(\w) \in 2\Z$ would require a more quantitative version of \Cref{def:anyons}. We make the following conjecture generalizing $2\pi i\, c(\w) \in 2\Z$ for the fractional quantum Hall effect:

\begin{conjecture}\label{conj} Under a quantitative form of \Cref{def:agree} and equivalence on $\EE(\w)$, if $p(\w) < \infty$, then
\begin{equation}
    2\pi i\, c(\w) \in \bigcup_{\ell = 1}^{p(\w)} \tfrac{2}{m(\ell)} \cdot \Z, \qquad m(\ell) = \begin{cases} 2\ell & \text{if $\ell$ is even} \\ \ell & \text{if $\ell$ is odd}  \end{cases}
\end{equation}
\end{conjecture}

For instance, if $p(\w) = 3$, \Cref{conj} would give
\begin{equation}
    2\pi i\, c(\w) \in 2\Z \cup \tfrac{1}{2} \Z \cup \tfrac{2}{3} \Z = \big\{\dots, 0, \tfrac{1}{2}, \tfrac{2}{3}, 1, \tfrac{4}{3}, \tfrac{3}{2}, 2, \dots\big\}
\end{equation}
In particular, the fractional Hall conductances $1/3, 5/3$, and more generally $\tfrac{n}{3}$ with $n$ coprime to $6$, are not allowed. Equivalently, a quantum spin system on $\Z^2$ with Hall conductance $2\pi i\, c(\w) = \frac{1}{3}$ has $p(\w) \geq 6$, i.e. at least $6$ anyonic classes for the ground state. 

\subsection{Use of AI tools} For this work, I have strongly benefitted from interactions with Claude Opus 5.5 and Fable 5.1. For better or for worse, AI tools in mathematics are probably here to stay. I hope that the mathematical community will develop ethical guidelines that can lead to finer and broader understanding of natural science phenomena. At a personal level, I believe that my interactions with Claude through the present project have sped up my understanding of the fractional quantum Hall effect. I followed a process that exemplifies one way to efficiently interact with AI systems. Let me describe the strategy here.

My objective was to understand the setup, assumptions and reasoning that give rise to a fractional Hall conductance in quantum spin systems. I was hoping for a framework that relied on e.g. Lieb--Robinson bounds and quasi-adiabatic continuation only -- as in, for instance, \cite{KS20} for the integer quantum Hall effect. Some other works \cite{BBDF21,BCFO25} already showed rationality of the Hall conductance but they use more sophisticated and algebraic assumptions than I was ready to settle for, such as approximate Haag duality. 

Showing fractionalization of the Hall conductance requires starting from the Kubo formula rather than other forms (e.g. indices).
Directly asking Claude to explain why we would expect $2\pi i\, c(\w) \in \Q$ did not provide a satisfying answer. As with pre-LLM research, I aimed for simpler goals. I realized that I needed a stronger understanding of the quantization of Hall conductance in single particle systems. The proofs I knew require algebraic manipulations that I sometimes find mystifying. Instead of relying on them, I asked Claude to write the Hall conductance as one of the simplest, yet most versatile, and obviously integer expressions I know: a winding number. 

Claude provided an elegant answer, which, after my personal simplifications, boils down to the following. Given $P$ a selfadjoint projector on $\ell^2(\Z^2)$ with a kernel exponentially decaying off-diagonal, and $\Lambda_1, \Lambda_2$ the indicator functions of $\{x_1 > 0\}$ and $\{x_2 > 0\}$, the Hall conductance of $P$ is
\begin{equation}
    c(P) = \Tr [P\Lambda_1 P, P \Lambda_2P].
\end{equation}
Introduce now
\begin{equation}
    \alpha(P) = \Tr\big(\Lambda_1-V\Lambda_1V^*\big), \qquad V = e^{2i\pi P \Lambda_2P}.
\end{equation}
Because $V$ commutes with $P$ and $P^\perp V = P^\perp$, we have
\begin{align}
    \alpha(P) & = \Tr\big(P(\Lambda_1-V\Lambda_1V^*)P\big) + \Tr\big(P^\perp(\Lambda_1-V\Lambda_1V^*)P^\perp\big) \\ & = \Tr\big(P\Lambda_1P-VP\Lambda_1PV^*\big)
    \\
& = 2i\pi\int_0^1\Tr\big(V_t[P\Lambda_1P,P\Lambda_2P]V_t^*\big)\,dt = 2\pi i\, c(P). \label{eq:1m}
\end{align}
In the last line, we used $\frac{d}{dt}V_tP\Lambda_1PV_t^* = 2i\pi V_t[P\Lambda_2P,P\Lambda_1P]V_t^*$ for $V_t = e^{2i\pi t P\Lambda_2P}$. It then remains to prove that $\alpha(P)$ is an integer. We first justify that the function $g(z) = z^{\alpha(P)}$ is holomorphic on $\C\setminus\{0\}$. Indeed, using the exponential relation between trace and Fredholm determinant, we have informally:
\begin{equation}\label{eq:Det}
    g(z) = z^{\Tr (\Lambda_1-V\Lambda_1V^*)} = \Det(z^{\Lambda_1} z^{-V\Lambda_1V^*}) = \Det(z^{\Lambda_1} V z^{-\Lambda_1}V^*).
\end{equation}
Because $\Lambda_1$ has spectrum in $\{0,1\}$, the functions $z^{\Lambda_1} = 1+(z-1)\Lambda_1$ and $z^{-\Lambda_1} = 1+(z^{-1}-1)\Lambda_1$ have (at worst) a simple pole at $0$. Standard locality properties show the validity of the equality between the left-hand side and right-hand side of \eqref{eq:Det} (the middle one remaining formal). This implies that $g$ is holomorphic on $\C\setminus\{0\}$. Hence its winding number at $0$, $\alpha(P) = 2\pi i\, c(P)$, is an integer.

I then had Claude use this approach as a baseline to prove integer quantization of the Hall conductance in the non-anyonic case. It relied on \Cref{thm:index}, whose original proof relied on the above winding number approach. I eventually favored an admittedly longer but more physical proof, and established the link with \cite{BST25}. After my simplifications, the passage from \Cref{thm:index} to \Cref{thm:main} used some  arguments from \cite{KS20} and rewrote the index as the integral of the traced Heisenberg dynamics, which is time-independent and equal to $c(\w)$ by cyclicity of the trace. This algebraic manipulation shares a lot with \eqref{eq:1m} in  Claude's approach to the single-particle setting. Brought together, these steps provided a proof of $2\pi i\, c(\w) \in \Z$ which adapted with nearly no change to the finite-type anyons, yielding $2\pi i\, c(\w) \in \Q$ there. My own simplifications, edits and grain of salt produced the present note. 

From a global perspective, this description exposes a way to perform research using LLMs: identify important questions at a personal level; orient LLMs towards simpler situations; provide directions, ideas, and a framework; solve these simpler questions with LLM assistance; then return to the original project. I hope that this strategy can help other scientists advance their own investigations.

\subsection*{Acknowledgment} I am indebted to Jacob Shapiro for explaining his work \cite{BST25} to me during the workshop ``Mathematical Aspects of 2D Quantum Materials and Meta-materials'' at IMSI organized by Guillaume Bal, Junshan Lin, Mitchell Luskin and Michael Weinstein.  I am grateful to NSF for supporting my research through the CAREER grant DMS-2439949.

\section{Material for quantum spin systems in infinite volume}\label{sec:material}

Here we review some standard facts on gapped quantum spin systems in infinite volume. We also record the functional-analytic framework and technical estimates that will be used later. 

\subsection{\texorpdfstring{$C^*$-algebras}{C*-algebras}}\label{sec:Cstar} We review here the construction of the $C^*$-algebra $\AA$ introduced in \Cref{sec:spins} and we define rigorously its subalgebra $\Al$. 

We start with quantum spin systems on a finite set $S \subset \Z^2$. In this setup, wavefunctions are elements of the Hilbert space 
\begin{equation}
    \HH_S = \bigotimes_{x \in S} \C^d,
\end{equation} 
where $d$ is the number of internal degrees of freedom (for instance, $d=3$ for spin $1$ particles). The observables are bounded operators on $\HH_S$; they form the algebra $\BB(\HH_S)$. For $S \subset S'$, the algebra $\BB(\HH_S)$ canonically embeds in $\BB(\HH_{S'})$. Therefore, they form a nested system of $C^*$-algebras, and we may define their union as a direct limit:
\begin{equation}
    \Af = \bigcup_{S \subset \Z^2} \BB(\HH_S).
\end{equation}
This limit comes with a $C^*$-algebra structure. The algebra $\AA$ is the closure of $\Af$ for the norm topology. We refer to the elements of $\Af$ as observables with finite supports; and to the elements of $\AA$ as quasilocal. For $X \subset \Z^2$, the algebra
\begin{equation}
    \AA_X \defeq \overline{ \bigcup_{S \subset X} \BB(\HH_S) }
\end{equation}
is a subset of $\AA$; we say that its elements have support in $X$. We note that for $S$ finite, $\AA_S$ identifies canonically with $\BB(\HH_S)$.

We now discuss observables with good approximations by elements of $\AA_X$. We use the analytic framework introduced in \cite[\S2.3]{KS22}.
For $X \subset \Z^2$ and $r > 0$, denote by $B_r(X)$ the set of points of $\Z^2$ at distance at most $r$ from $X$. We say that an observable $A \in \AA$ is supported near $X$ if for each $N$,
\begin{equation}
   f_{X,N}(A) \defeq \| A \| + \sup_{r > 0} r^N \dist(A,\AA_{B_r(X)}) < \infty.
\end{equation}
Equivalently, $A \in \AA$ is supported near $X$ if for any $N$, we can find $C_N > 0$ such that for all $r$, there is $A' \in \AA$ supported in $B_r(X)$ with 
\begin{equation}
    \| A - A' \| \leq C_N \lr{r}^{-N}.
\end{equation}
We denote by $\AnX$ the algebra of observables supported near $X$; it is a Fr\'echet space for the family of norms $f_{X,N}$. For $x \in \Z^2$, we simply write $\AA_x$ for $\widetilde{\AA}_{\{x\}}$. As a shortcut, we will write $\Al$ for the algebra of observables supported near $0$ -- in other words, the closure of $\Af$ under the norms $f_{0,N}$. It corresponds to observables that are well approximated by observables with finite support.

Operators with disjoint support commute. An associated inequality for observables $A \in \AnX$, $A' \in \AnY$ supported near distant sets is
\begin{equation}\label{eq:1d}
    \| [A,A'] \| \leq 8^{N+1} \cdot f_{X,N}(A) \cdot f_{Y,N}(A') \cdot \dist(X,Y)^{-N}.
\end{equation}
See e.g. \cite[\S2.1]{KS20}.

\subsection{Chains} A chain $B$ is a collection $\{B_x : \ x \in \Z^2\}$ of selfadjoint observables $B_x \in \AA$ localized near $x$ uniformly:
\begin{equation}
   \sup_{x \in \Z^2} f_{x,N}(B_x) < \infty.
\end{equation}
We understand a chain $B$ as the formal sum $\sum_{x \in \Z^2} B_x$. While such a sum is not an element of $\AA$, it acts by commutation on elements of $\Al$ as 
\begin{equation}
    [B,A] = \sum_{x \in \Z^2} [B_x,A] \in \Al,
\end{equation}
because the sum in the right-hand side converges absolutely for the $f_{0,N}$-norms. Moreover, for each $N$, we have
\begin{equation}\label{eq:chain}
    f_{0,N}( [B,A] ) \leq C_N \Big( \sup_{x \in \Z^2} f_{x,N+2}(B_x) \Big) \cdot f_{0,N+2}(A),
\end{equation}
for a constant $C_N$ depending only on $N$. 

We can then talk about the Heisenberg dynamics generated by the chain $B$. The ODE 
\begin{equation}
    \dfrac{dA(t)}{dt} = i[B,A(t)], \qquad A(0) = A  \in \Al 
\end{equation}
has a unique solution in $C^1(\R,\Al)$, which we denote by $\tau_t^B(A)$. The underlying construction uses a Lieb--Robinson bound in finite volume that passes to the infinite-volume limit. It comes with the following bound: for each $T, N$, there exists $C > 0$ such that for all $x$:
\begin{equation}\label{eq:LRshort}
    f_{x,N}(\tau^B_t(A)) \leq C f_{x,N}(A), \qquad |t| \leq T, \ A \in \Al.
\end{equation}
See for instance \cite[Prop.~E.1]{KS22}. In other words, $\tau_t^B$ is an automorphism of $\AA_x$, with norm bounded uniformly in $x \in \Z^2$ and $t$ in compact sets. 

For the chain $H$, we have a quantitative estimate for large $t$:
\begin{equation}\label{eq:LRlong}
    f_{x,N}(\tau^H_t(A))\le C_N \lr{t}^N f_{x,N}(A), \qquad A\in \Al
\end{equation}
See for instance \cite[Prop.~E.1]{KS22}. 
The improved bound \eqref{eq:LRlong} relies on the fact that every $h_x$ is supported in a ball of radius independent of $x$, and on the Lieb--Robinson bound, which predicts that the essential support of $\tau^H_t(A)$ grows at worst linearly with $t$.  Because the function $\kappa$ introduced in \eqref{eq:filter} decays faster than any polynomial, the map $\II$ defined in \eqref{eq:filter} is continuous on $\AA_x$ for the topology induced by the norms $f_{x,N}$: for all $N$, there exists $C_N > 0$ such that
\begin{equation}\label{eq:1e}
    f_{x,N}(\II(A))\le C_N f_{x,N}(A), \qquad A \in \AA_x.
\end{equation}

\subsection{Dynamics approximation} If two chains coincide near a point, the Heisenberg dynamics of an observable supported at that point for either chain coincide. The following result formalizes this statement:

\begin{lemma}\label{lem:dynapprox} Let $B$ and $B'$ be two chains, and let
\begin{equation}
    \DD \defeq \big\{ x \in \Z^2 : \ B_x \neq B'_x \big\}.
\end{equation}
For every $T > 0$ and $N \geq 3$, there exists $C > 0$ such that for all $y \in \Z^2$:
\begin{equation}\label{eq:dynapprox}
    \big\| \tau_t^B(A) - \tau_t^{B'}(A) \big\| \leq C \dist(y,\DD)^{-N+2} f_{y,N}(A), \qquad A \in \Any, \ |t| \leq T.
\end{equation}
\end{lemma}

\begin{proof} We assume $0 \leq t \leq T$; the case $t < 0$ is identical. For $s \in [0,t]$, let
\begin{equation}
    F(s) \defeq \tau_s^B\big(\tau_{t-s}^{B'}(A)\big), \qquad \text{so that} \qquad F(0) = \tau_t^{B'}(A), \quad F(t) = \tau_t^B(A).
\end{equation}
Since $\tau_s^B$ and $\tau_s^{B'}$ are generated by $i[B,\cdot\,]$ and $i[B',\cdot\,]$, we have
\begin{equation}
    F'(s) = \tau_s^B\Big( i\big[B,\tau_{t-s}^{B'}(A)\big] - i\big[B',\tau_{t-s}^{B'}(A)\big] \Big) = \tau_s^B\Big( i\big[B-B',\tau_{t-s}^{B'}(A)\big] \Big).
\end{equation}
Integrating over $s \in [0,t]$ and using that $\tau_s^B$ preserves the norm, we deduce that
\begin{equation}\label{eq:dynint}
    \big\| \tau_t^B(A) - \tau_t^{B'}(A) \big\| \leq \int_0^t \Big\| \big[B-B',\tau_{t-s}^{B'}(A)\big] \Big\| \, ds.
\end{equation}
Fix $s \in [0,t]$ and let $A_s \defeq \tau_{t-s}^{B'}(A)$. By \eqref{eq:LRshort}, $f_{y,N}(A_s) \leq C f_{y,N}(A)$. The terms $B_x - B'_x$ vanish unless $x \in \DD$; hence by \eqref{eq:1d}:
\begin{equations}
    \big\| [B-B',A_s] \big\| \leq \sum_{x \in \DD} \big\| [B_x - B'_x,A_s] \big\| \leq 8^{N+1} \sup_{x \in \Z^2} f_{x,N}(B_x - B'_x) \cdot f_{y,N}(A_s) \sum_{x \in \DD} \lr{x-y}^{-N}
    \\
    \leq C \dist(y,\DD)^{-N+2} f_{y,N}(A).
\end{equations}
Plugging this bound in \eqref{eq:dynint} and using $0\leq t \leq T$ proves \eqref{eq:dynapprox}. 
\end{proof}

\subsection{Invariance of quantum states} 

\begin{definition}\label{def:inv} Let $B$ be a chain. A quantum state $\w$ is $B$-invariant if
\begin{equation}
    \w\big([B,A]\big) = 0 \qquad \text{for all } A \in \Af.
\end{equation}
\end{definition}

Equivalently, $\w$ is $B$-invariant if $\w \circ \tau_t^B = \w$ for all $t \in \R$. Unsurprisingly:

\begin{lemma}\label{lem:pure}  Let $\w$ be a gapped ground state of $H$. Then $\w$ is pure, $H$-invariant and $Q$-invariant.
\end{lemma}

We refer to \cite[\S5.3]{BR97} for the proof of $H$-invariance and purity. We postpone $Q$-invariance to the next section; see also \cite[\S2.3]{KS20}.

\subsection{The Hall conductance}\label{sec:hallcond} 
\begin{figure}[t]
\centering
\begin{minipage}{0.42\linewidth}
\centering
\includegraphics{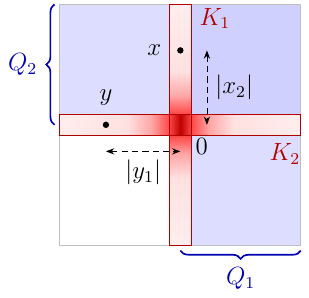}
\end{minipage}\hfill
\begin{minipage}{0.53\linewidth}
\setlength{\captionindent}{0pt}
\caption{The chains $K_1$ and $K_2$ are supported in the strips $\{|x_1| \leq 1\}$ and $\{|x_2| \leq 1\}$, i.e. near the boundaries of the supports of $Q_1$ and $Q_2$. Since $[Q,K_{1x}]=0$, $[Q_2,K_{1x}]$ can be computed from charges in either $\{x_2>0\}$ or $\{x_2 \leq 0\}$, so $[Q_2,K_{1x}]$ is $O(\lr{x_2}^{-\infty})$. Likewise, $[Q_1,K_{2y}]$ is $O(\lr{y_1}^{-\infty})$, and $[K_{1x},K_{2y}]$ is small unless $x$ and $y$ are both near $0$.}
\label{fig:hallcond}
\end{minipage}
\end{figure}

Here, we make sense of $[\tQ_1,\tQ_2]$ as an element of $\AA$. This will justify that the Hall conductance \eqref{eq:hall} is well-defined. The underlying geometry is summarized in \Cref{fig:hallcond}.

(a) We first remark that
\begin{equations}
    [Q_1,h_x] = \sum_{y \in \Z^2, y_1 > 0} [q_y,h_x] = \sum_{y \in B_{1}(x), y_1 > 0} [q_y,h_x],
    \\
    [Q_1,h_x] = [Q,h_x] - [Q-Q_1,h_x] = -\sum_{y \in \Z^2, y_1 \leq 0} [q_y,h_x] = -\sum_{y \in B_{1}(x), y_1 \leq 0} [q_y,h_x].
\end{equations}
Hence, $[Q_1,h_x]$ is supported in $B_{1}(x)$, vanishes unless $|x_1| \leq 1$, and commutes with $Q$.

(b) Consider now 
\begin{equation}
    K_{1x} = \II(i[Q_1,h_x]) \in \AA_x, \qquad x \in \Z^2.
\end{equation}
It commutes with $Q$; it vanishes unless $|x_1| \leq 1$; and by \eqref{eq:1e}, it is in $\AA_x$ with $f_{x,N}$-norms bounded uniformly in $x$. Using that $q_y \in \AA_y$ and $K_{1x} \in \AA_x$ through the bound \eqref{eq:1d}, we have for every $N$, a constant $C_N > 0$ such that
\begin{equations}\label{eq:Q2K1}
    \big\| [Q_2,K_{1x}] \big\|= \Big\| \sum_{y \in \Z^2, y_2 > 0} [q_y,K_{1x}] \Big\| \leq C_N \sum_{y \in \Z^2, y_2 > 0} \lr{x-y}^{-N}
    \\
    \big\| [Q_2,K_{1x}] \big\| = \big\| [Q-Q_2,K_{1x}]  \big\| = \Big\| \sum_{y \in \Z^2, y_2 \leq 0} [q_y,K_{1x}] \Big\| \leq C_N \sum_{y \in \Z^2, y_2 \leq 0} \lr{x-y}^{-N}
\end{equations}
In the second line, we used that $K_{1x}$ commutes with $Q$.
Taking the minimum of the two bounds \eqref{eq:Q2K1} and summing over $y$ produces $\big\| [Q_2,K_{1x}] \big\| \leq C_N \lr{x_2}^{-N+2}$. Because $K_{1x}$ vanishes unless $|x_1| \leq 1$, we deduce that $\big\| [Q_2,K_{1x}] \big\| \leq C_N \lr{x}^{-N+2}$. Therefore, the sum
\begin{equation}\label{eq:sumQ2K1}
    \sum_{x \in \Z^2} [Q_2,K_{1x}]
\end{equation}
converges absolutely and defines an element of $\AA$. 

(c) Likewise we define 
\begin{equation}
    K_{2y} = \II(i[Q_2,h_y]) \in \AA_y, \qquad y \in \Z^2.
\end{equation}
We note that the terms $K_{2y}$ vanish unless $|y_2| \leq 1$. Moreover, they are in $\Any$ (with norms $f_{y,N}$ bounded uniformly in $y$); hence they form a chain, $K_2$. Using the bound \eqref{eq:1d}, we have
\begin{equation}
    \sum_{x,y \in \Z^2} \big\| [K_{1x},K_{2y}] \big\| \leq C_N \sum_{x,y \in \Z^2} \lr{x-y}^{-N} \lr{x_1}^{-N} \lr{y_2}^{-N} \leq C_N \sum_{x,y \in \Z^2} \lr{x}^{-N/2} \lr{y}^{-N/2} < \infty.
\end{equation}
It follows that the sums
\begin{equation}\label{eq:sumK1K2}
   \sum_{x,y \in \Z^2} [K_{2y},K_{1x}] = \sum_{x \in \Z^2} [K_2,K_{1x}]
\end{equation}
converge absolutely and define an element of $\AA$. Together with (b) and with $\tQ_2$ the chain $Q_2+K_2$, this shows that the sum 
\begin{equation}\label{eq:sumtQ2K1}
    \sum_{x \in \Z^2} [\tQ_2,K_{1x}]
\end{equation}
converges absolutely and defines an element of $\AA$.

(d) Arguing as in (b),
\begin{equation}\label{eq:sumQ1K2}
    \sum_{y \in \Z^2} [Q_1,K_{2y}]
\end{equation}
converges absolutely and defines an element of $\AA$. In particular, \eqref{eq:sumQ2K1}, \eqref{eq:sumK1K2} and \eqref{eq:sumQ1K2} imply that
\begin{equation}\label{eq:Q1Q2}
   [\tQ_1,\tQ_2] \defeq \sum_{y \in \Z^2} [Q_1,K_{2y}] - \sum_{x \in \Z^2} [\tQ_2,K_{1x}]
\end{equation}
converges absolutely and defines an element of $\AA$. We justify the  notation $[\tQ_1,\tQ_2]$ above via $\tQ_1 = Q_1+K_1$, $\tQ_2=Q_2+K_2$, and $[q_x,q_y] = 0$. 

Hence, the Hall conductance formula \eqref{eq:hall} rigorously means
\begin{equation}\label{eq:c2sums}
    c(\w) = \sum_{y \in \Z^2} \w([Q_1,K_{2y}]) - \sum_{x \in \Z^2} \w([\tQ_2,K_{1x}]),
\end{equation}
where each sum converges absolutely. In fact, all terms in the second sum vanish, and hence

\begin{proposition}\label{prop:c} We have
    \begin{equation}\label{eq:cprop}
    c(\w) = \sum_{y \in \Z^2} \w([Q_1,K_{2y}]),
\end{equation}
with the sum converging absolutely.
\end{proposition}

The key input is that $\w$ is $\tQ_2$-invariant, see e.g.\ \cite[\S2.3]{KS20}.
In order to prove \Cref{prop:c}, we will use the following identity, which appears in \cite[\S2.2]{KS20}:

\begin{lemma}\label{lem:filter} Let $A,B \in \Af$. Then
    \begin{equation}\label{eq:1n}
        \w\big(\big[\II(i[H,B]),A\big]\big) = \w\big([B,A]\big).
    \end{equation}
\end{lemma}

\begin{proof}[Proof of \Cref{lem:filter}]   
 1.   First swap $\II$ and $\w$ to get 
    \begin{equations} \w\big(\big[\II(i[H,B]),A\big]\big) =
        \int_\R \kappa(t) \w\big(\big[\tau_t^H(i[H,B]),A\big]\big) dt = \int_\R \kappa(t) \w\big(\big[i[H,\tau_t^H(B)],A\big]\big) dt
        \\
        = \int_\R \kappa(t) \w\Big(\Big[\dfrac{d \tau_t^H(B)}{dt},A\Big]\Big) dt = \int_\R \kappa(t) \dfrac{d}{dt}\w\big(\big[\tau_t^H(B),A\big]\big) dt
        \\
        = \int_\R f'(t) \kappa(t) dt, \qquad f(t) = \w\big(\big[\tau_t^H(B),A\big]\big).
    \end{equations}

2. We note that $f' \in L^\infty \subset \SS'$ (the space of tempered distributions). Hence its Fourier transform is also a tempered distribution. We now justify that $\hf$ is supported in $\{|\xi| \geq \delta\}$.  Define the functions 
    \begin{equation}
        G_{A,B}(t) = \w\big(A^* \tau_t^{H}(B)\big) -\w(A^*) \w(B), \qquad g(t) = G_{A,A}(t).
    \end{equation}
    The function $g$ is bounded, hence it is a tempered distribution, and so is its Fourier transform. We justify that $\hg$ is nonnegative. Given $u \in \SS$, we define 
    \begin{equation}
        A_u = \int \overline{u(t)}\, \tau_t^H(A)\, dt. 
    \end{equation}
    We have the following inequality:  
    \begin{equations}\label{eq:1o}
        \dfrac{1}{2\pi}\lr{\hg,|\hu|^2} = \dfrac{1}{2\pi}\lr{\hu \ \hg, \hu} = \lr{u*g,u} = \int u(s)\, \overline{u(t)} \cdot g(t-s) ds dt 
        \\
        = \int u(s)\, \overline{u(t)} \cdot \w\big(\tau_s^H(A^*) \tau_t^H(A) \big) ds dt - \int u(s)\, \overline{u(t)} |\w(A)|^2 ds dt  = \w(A_u^* A_u) - |\w(A_u)|^2 \geq 0.
    \end{equations}
    In the second equality, we used Plancherel; in the fourth, we used that $\w$ is $H$-invariant; in the last, Cauchy--Schwarz. This implies that $\hg \geq 0$. 
    
    We now establish that $\hg$ is supported in $\{\xi \leq -\delta\}$. We have
\begin{equations}
   \dfrac{\delta}{2\pi} \lr{\hg,|\hu|^2} = \delta \big( \w(A_u^* A_u) - |\w(A_u)|^2 \big) \leq \w(A_u^*[H,A_u]) = \int u(s)\, \overline{u(t)} \cdot \w\big(\tau_s^H(A^*) [H,\tau_t^H(A)] \big) ds dt
    \\
    = -i\int u(s)\, \overline{u(t)} \cdot g'(t-s) ds dt = -i\lr{u*g',u} = -\dfrac{1}{2\pi}\lr{\xi \hu \ \hg, \hu}.
\end{equations}
The first identity is \eqref{eq:1o}; the second is the spectral gap; the fourth uses the Heisenberg evolution; the last one is Plancherel. It establishes $(\xi+\delta)\hg \leq 0$, so $\hg$ must vanish for $\xi > -\delta$. 

Using polarization identities, we deduce that $G_{A,B}$ also has Fourier  support in $\xi \leq -\delta$. Therefore, 
$f(t) = G_{B^*,A}(-t) - G_{A^*,B}(t)$ has Fourier support in $|\xi| \geq \delta$, as claimed.

3. Define $\kappa_\epsi = \rho_\epsi * \kappa$ with $\rho_\epsi(x) = \epsi^{-1} \rho_1(\epsi^{-1} x)$ for $\rho_1 \in C_0^\infty(\R,\R)$ an even function of integral $1$. Then $\kappa_\epsi \rightarrow \kappa$ in $L^1$, so
\begin{equation}\label{eq:fwlim}
    \int_\R f'(t) \kappa(t) dt = \lim_{\epsi \rightarrow 0} \lr{f',\kappa_\epsi}.
\end{equation}

The pairing in \eqref{eq:fwlim} is understood in the sense of tempered distributions / Schwartz functions. We now perform a number of operations valid for such pairings:
\begin{equations}\label{eq:fwchain}
    \lr{f',\kappa_\epsi}
     = \frac{1}{2\pi} \lr{\widehat{f'}, \widehat{\kappa_\epsi}} = \frac{1}{2\pi} \lr{-i\xi \hf, \hkappa \widehat{\rho_\epsi}}
    \\
    = \frac{1}{2\pi} \lr{-i\xi \hf, \dfrac{\chi(\xi)}{i\xi}\widehat{\rho_\epsi}} = \frac{1}{2\pi} \lr{\hf, \chi \widehat{\rho_\epsi}} = \frac{1}{2\pi} \lr{\hf, \widehat{\rho_\epsi}} = \lr{f, \rho_\epsi} = \rho_\epsi * f(0).
\end{equations}
The first equality is Plancherel for tempered distributions. The second uses $\widehat{f'} = -i\xi \hf$ as well as $\widehat{\kappa_\epsi} = \hkappa \widehat{\rho_\epsi}$. In the third equality, $\chi$ is a smooth, real-valued function equal to $1$ for $|\xi| \geq \delta/2$ and to $0$ near $0$; hence $\hkappa(\xi) = \chi(\xi)/(i\xi)$ on a neighborhood of the support of $\hf$. The fourth uses $\xi \cdot \chi(\xi)/\xi = \chi(\xi)$. The fifth uses $\chi = 1$ on a neighborhood of the support of $\hf$. The sixth is Plancherel again. The seventh simply rewrites $\lr{f, \rho_\epsi}$.

Finally, because  $f$ is continuous, we obtain from \eqref{eq:fwlim} and \eqref{eq:fwchain} that:
\begin{equation}
    \w\big(\big[\II(i[H,B]),A\big]\big) = \int_\R f'(t) \kappa(t) dt = \lim_{\epsi \rightarrow 0} \lr{f',\kappa_\epsi} = \lim_{\epsi \rightarrow 0} \rho_\epsi * f(0) = f(0) = \w\big([B,A]\big).
\end{equation}
This completes the proof.
\end{proof}

\begin{proof}[Proof of \Cref{prop:c}] Let $A \in \Af$. With all sums converging absolutely,
\begin{equations}
   \w\big([\tQ_2,A]\big) = \sum_{x \in \Z^2, x_2>0} \w\big([q_x,A]\big) - \sum_{x \in \Z^2, x_2 > 0} \w\big(\big[\II(i[H,q_x]),A\big]\big)
   \\
   = \sum_{x \in \Z^2, x_2>0} \w\big([q_x,A]\big) - \sum_{x \in \Z^2, x_2 > 0} \w\big([q_x,A]\big) = 0.
\end{equations}
In the second equality, we applied \Cref{lem:filter} with $B = q_x$.  This shows that $\w$ is $\tQ_2$-invariant. 

The identity $\w\big([\tQ_2,A]\big) = 0$ for all $A \in \Af$ extends to all $A \in \Al$ by density. Therefore, $\w([\tQ_2,K_{1x}]) = 0$ for every $x \in \Z^2$. Plugging this identity into \eqref{eq:c2sums} proves \eqref{eq:cprop}.
\end{proof}

Although the definition \eqref{eq:hall} involves the Hamiltonian $H$ through \eqref{eq:filter}, the Hall conductance depends only on the state $\w$. We will not use this result in this work, but it is worth knowing. 

\begin{corollary}\label{cor:indepH} The Hall conductance of a ground state $\w$ depends only on $Q$ and on $\w$, but not on $\kappa$, $\delta$ or $H$.
\end{corollary}

\begin{proof} Let $H'$ be another Hamiltonian as in \Cref{sec:spins} with gap $\delta'$ and ground state still $\w$. Fix $\kappa'$ satisfying the assumptions of \eqref{eq:kappa} but with $\delta'$ in place of $\delta$. Define $\tQ'_1, \tQ'_2$, $c'(\w)$ accordingly. By \eqref{eq:Q1Q2} and \eqref{eq:sumK1K2},
\begin{equation}
    [\tQ_1,\tQ_2] = \sum_{y \in \Z^2} [Q_1,K_{2y}] - \sum_{x \in \Z^2} [Q_2,K_{1x}] + \sum_{x,y \in \Z^2} [K_{1x},K_{2y}],
\end{equation}
and likewise for $[\tQ'_1,\tQ'_2]$. We subtract the two identities and use $[K_{1x},K_{2y}] - [K'_{1x},K'_{2y}] = [K_{1x},D_{2y}] - [K'_{2y},D_{1x}]$, where $D_{jx} \defeq K_{jx} - K'_{jx}$, $j = 1,2$. This gives
\begin{equation}\label{eq:indepH}
    [\tQ_1,\tQ_2] - [\tQ'_1,\tQ'_2] = \sum_{y \in \Z^2} [\tQ_1,D_{2y}] - \sum_{x \in \Z^2} [\tQ'_2,D_{1x}].
\end{equation}
The above sums converge absolutely because $D_{2y}$ commutes with $Q$, lies in $\Any$ with $f_{y,N}$-norms bounded uniformly in $y$, and vanishes unless $|y_2| \leq 1$ -- and similarly for $D_{1x}$. 

Since $\w$ is a gapped ground state of $H$ and $H'$, it is $\tQ_1$- and $\tQ'_2$-invariant. Therefore, applying $\w$  on both sides of \eqref{eq:indepH} gives:
\begin{equation}
    c(\w) - c'(\w) = \w([\tQ_1,\tQ_2]) - \w([\tQ'_1,\tQ'_2]) = \sum_{y \in \Z^2} \w([\tQ_1,D_{2y}]) - \sum_{x \in \Z^2} \w([\tQ'_2,D_{1x}]) = 0.
\end{equation}
This completes the proof. 
\end{proof}

We are now ready to prove that $\w$ is $Q$-invariant (see \Cref{lem:pure}).

\begin{proof}[Proof that $\w$ is $Q$-invariant] Let $A \in \Af$. We have:
\begin{equations}\label{eq:Qinv}
    \w\big([Q,A]\big) = \sum_{x \in \supp A} \w\big([q_x,A]\big) = \sum_{x \in \Z^2} \w\big(\big[\II(i[H,q_x]),A\big]\big) = \sum_{x \in \Z^2}\sum_{y \in \Z^2} \w\big(\big[\II(i[h_y,q_x]),A\big]\big)
\end{equations}
The first sum converges absolutely, the second uses \Cref{lem:filter}. The third identity uses 
\begin{equation}
   \II(i[H,q_x]) = \sum_{y \in \Z^2} \II(i[h_y,q_x])
\end{equation}
with again absolute convergence in $\AA$. We now justify that the double sum on the right-hand side of \eqref{eq:Qinv} converges absolutely. When $|x-y| \leq 1$, $\II(i[h_y,q_x])$ is localized near $x$, and by \eqref{eq:1d}, \eqref{eq:1e} and $A \in \Af$:
\begin{equation}\label{eq:Qinvbd}
   \big\| \big[\II(i[h_y,q_x]),A\big] \big\| \leq C \cdot  f_{x,6}(\II(i[h_y,q_x])) f_{0,6}(A) \cdot  \lr{x}^{-6} \leq C \lr{x}^{-6}.
\end{equation}
The terms $[h_y,q_x]$ vanish when $|x-y| > 1$, so \eqref{eq:Qinvbd} extends to all $x,y$ as
\begin{equation}
   \big\| \big[\II(i[h_y,q_x]),A\big] \big\| \leq C \lr{x}^{-3} \lr{y}^{-3}.
\end{equation}
This implies that the double sum on the right-hand side of \eqref{eq:Qinv} converges absolutely, as claimed.

We now swap the sums over $x$ and $y$. This gives:
\begin{equations}
    \w\big([Q,A]\big) 
    = \sum_{y \in \Z^2}\sum_{x \in \Z^2} \w\big(\big[\II(i[h_y,q_x]),A\big]\big) = \sum_{y \in \Z^2} \w\big(\big[\II(i[h_y,Q]),A\big]\big) = 0.
\end{equations}
In the last equality, we used that $[Q,h_y] = 0$ for every $y$. This completes the proof. 
\end{proof}

\section{The charge created by a local excitation is quantized}

In this section, we record the following result, due to \cite{BST25}, that generalizes the index of a pair of projections \cite{ASS94} to the many-body setting:

\begin{theorem}\label{thm:index}
Let $\omega$ be a pure $Q$-invariant state, and let $U\in\Al$ be a unitary such that $\psi\defeq\omega\circ\Ad_U$ is also $Q$-invariant. Then
\begin{equation}
    \omega\big(U[Q,U^*]\big)\in\Z.
\end{equation}
\end{theorem}

The idea is that since $\psi$ and $\w$ are both pure and $Q$-invariant, they are informally eigenvectors of $Q$. Since $Q$ has integer spectrum, we expect 
\begin{equation}
    \psi(Q) - \w(Q)= \w(U Q U^* - Q) = \omega\big(U[Q,U^*]\big) \in \Z.
\end{equation}
\Cref{thm:index} was originally proved in \cite{BST25}. We propose here an alternative, GNS-free proof. Specifically, we write $U$ as the sum of terms $F_k$, interpreted as excitations that add charge $k$ to $\w$ with probability $p_k = \w(F_k^* F_k)$. The quantity $\omega\big(U[Q,U^*]\big)$ is the expected added charge. To justify that it is an integer, we use purity to show that $p_k$ is a point mass distribution. This requires the following result:

\begin{lemma}\label{lem:purity} Let $\w$ be a pure state.\begin{itemize}
    \item[(a)] If $\eta$ is a positive linear functional on $\AA$ such that $\w-\eta\ge0$, then $\eta=\eta(1)\,\w$.
    \item[(b)] If $\w$ is invariant under a unitary $W$, then $|\w(W)| = 1$.
\end{itemize}
\end{lemma}

Condition (a) is sometimes taken as a definition of purity, see e.g. \cite[\S2.3]{BR87}. Informally, (b) means that $\w$ is an eigenvector of a unitary, and in particular the corresponding eigenvalue has modulus one. Statement (b) originally appeared in \cite[Lemma 2.7]{BST25}. We propose here a GNS-free proof.

\begin{proof} For (a), see for instance \cite[\S2.3]{BR87}. For (b), define for $|\lambda|=1$
\begin{equation}
    \eta_\lambda(A)=\tfrac14\,\omega\big((1+\lambda W)A(1+\lambda W)^*\big)
\end{equation}
This is positive, and because $\w$ is $W$-invariant, we have $\eta_\lambda+\eta_{-\lambda}=\omega$. So $\eta_\lambda\le\omega$, hence $\eta_\lambda=\eta_\lambda(1)\,\omega$. 

Apply this to observables of the form $A-\w(A)$: because $\w$ vanishes on such observables, 
\begin{align}\label{eq:laurent}
    0 = 4\eta_\lambda\big(A-\w(A)\big) & = \lambda\,\big(\omega(WA)-\w(W) \w(A)\big)+\bar\lambda\,\big(\omega(AW^*)-\w(A)\w(W^*)\big)
    \\
    & = \lambda\,\big(\omega(WA)-\w(W) \w(A)\big)+\lambda^{-1}\,\big(\omega(AW^*)-\w(A)\w(W^*)\big)
\end{align}
This is a meromorphic expression of $\lambda$ equal to $0$, hence all coefficients vanish. This yields $\omega(WA)=\omega(W)\,\omega(A)$ for every $A$. Then $A=W^*$ gives $|\omega(W)|=1$. 
\end{proof}

\begin{proof}[Proof of \Cref{thm:index}] 1. Consider the map $\theta\mapsto\tau^Q_\theta(U^*)$. It is $2\pi$-periodic because $Q$ has integer spectrum, and hence can be decomposed as a Fourier series:
\begin{equation}
    \tau^Q_\theta(U^*)=\sum_{k\in\Z}e^{ik\theta}F_k, \qquad F_k\defeq\frac1{2\pi}\int_0^{2\pi}e^{-ik\theta}\tau^Q_\theta(U^*)\,d\theta.
\end{equation}
Since $U \in \Al$, $F_k \in \Al$. We interpret $F_k$ as the part of $U$ that adds $k$ units of charge to $\w$. Specifically, since $\tau^Q_\te(F_k) = e^{ik \te} F_k$, we have $[Q,F_k] = k F_k$ and thus:
\begin{equation}
    \w(F_k^* Q F_k-F_k^* F_k Q) = \w(F_k^* [Q,F_k]) = k \w(F_k^* F_k).
\end{equation}
Moreover, for $k\neq l$, $\omega(F_l^*F_k)=0$, because
\begin{equation}
    \omega(F_l^*F_k)=\omega\big(\tau^Q_\theta(F_l^*F_k)\big)=e^{i(k-l)\theta}\,\omega(F_l^*F_k).
\end{equation}
Let $p_k = \w(F_k^* F_k)$, which we interpret as the probability that charge $k$ is added to $\w$ after excitation by $U$.  Then, unsurprisingly, $\w\left( U[Q,U^*] \right)$ is the averaged added charge:
\begin{equation}\label{eq:mean}
    \w\left( U[Q,U^*] \right) = \sum_k \w\left( F_k^*[Q,F_k] \right) = \sum_k k\, p_k = -i g'(0),
\end{equation}
where $g$ is given by
\begin{equation}\label{eq:charfun}
    g(\theta)\defeq\omega\big(U\tau^Q_\theta(U^*)\big)=\sum_{k\in\Z}p_k\,e^{ik\theta}.
\end{equation}
In order to show that $\w\left( U[Q,U^*] \right)$ is an integer $m$, it suffices to prove that $U$ adds exactly $m$ units of charge to $\w$, that is, that the probability distribution $\{p_k\}$ is a point mass at $m$.

2. As an intermediate step, we show that for all $\te$,  $|g(\te)|=1$. Let $W_\theta\defeq U\tau^Q_\theta(U^*)$. We note that
\begin{equation}
    \Ad_{W_\te} = \Ad_{U} {}\circ\tau^Q_\te\circ{} \Ad_{U^*} {}\circ\tau^Q_{-\te}.
\end{equation}
Using $\w \circ \Ad_U = \psi$ and that both $\w$ and $\psi$ are $Q$-invariant, we obtain:
\begin{align}
    \w \circ \Ad_{W_\te} = \w \circ \Ad_{U} {}\circ\tau^Q_\te\circ{} \Ad_{U^*} {}\circ\tau^Q_{-\te} &
    = \psi {}\circ\tau^Q_\te\circ{} \Ad_{U^*} {}\circ\tau^Q_{-\te}
    \\
    & = \psi \circ \Ad_{U^*} {}\circ\tau^Q_{-\te} = \w {}\circ\tau^Q_{-\te} = \w.
\end{align}
Hence $\w$ is $W_\te$-invariant. Because $\w$ is pure, we deduce from \Cref{lem:purity}(b) that $\w(W_\te) = g(\te)$ has modulus one.

3. By \eqref{eq:charfun}, the $p_k$ are the Fourier coefficients of $g$. By Parseval's identity and Step 2,
\begin{equation}
    \sum_{k\in\Z}p_k^2=\frac1{2\pi}\int_0^{2\pi}|g(\theta)|^2\,d\theta=1=\Big(\sum_{k\in\Z}p_k\Big)^2.
\end{equation}
Since the $p_k$ are nonnegative, this forces $p_kp_l=0$ for $k\neq l$: exactly one of the $p_k$ is nonzero. Then \eqref{eq:mean} gives $\omega(U[Q,U^*]) \in\Z$.
\end{proof}

\section{Integer quantum Hall effect}\label{sec:integer}

In this section we prove \Cref{thm:main}. That is, we justify that if $\w$ is a ground state of a charge-conserving gapped quantum spin system on $\Z^2$ with no anyons, then its Hall conductance $c(\w)$ is in $\Z/2\pi i$. 

\begin{proof}[Proof of \Cref{thm:main}]
    
\textbf{1.} Recall from \Cref{prop:c} that
\begin{equation}
    c(\w) = \sum_y \w\big([Q_1,K_{2y}]\big), \qquad K_{2y} = \II\big(i[Q_2,h_y]\big),
\end{equation}
with the sum converging absolutely. We define the following subsets of $\Z^2$:
\begin{equation}
    S = B_R(0) \cap \{x_1 \leq 0\}, \qquad X = \{x_1 > 0\} \sqcup S, \qquad X' = \{x_1 > 0\} \setminus B_R(0),
\end{equation}
see \Cref{fig:sets}. Because $S$ is finite and $\w$ is $\tQ_2$-invariant (see the proof of \Cref{prop:c}), we have:
\begin{equation}
    \sum_y \w\big([Q_S,K_{2y}]\big) = \sum_{y} \w\big([Q_S,K_{2y}+\1_{y_2>0} q_y]\big) = - \w\big([\tQ_2,Q_S]\big) = 0,
\end{equation}
with the sum converging absolutely. Therefore, we obtain
\begin{align}
    c(\w) = \sum_y \w\big([Q_1+Q_S,K_{2y}]\big) & = \sum_{y} \w\big([Q_X,K_{2y}]\big) 
    \\
    & = \sum_{y_1 > 0} \w\big([Q_X,K_{2y}]\big) + \sum_{y_1 \leq 0} \w\big([Q_X,K_{2y}]\big). \label{eq:1f}
\end{align}

\begin{figure}[b]
\centering
\begin{minipage}{0.42\linewidth}
\centering
\includegraphics{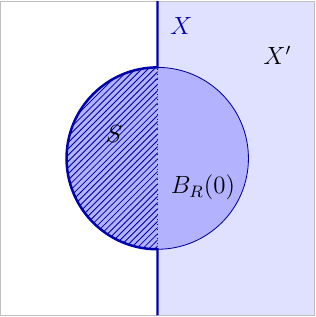}
\end{minipage}\hfill
\begin{minipage}{0.53\linewidth}
\setlength{\captionindent}{0pt}
\caption{The sets in the proof of \Cref{thm:main}. The set $X$ (shaded, to the right of the thick line) is the disjoint union of $B_R(0)$ (dark blue) and $X'$ (light blue); $S$ is the left half of $B_R(0)$ (hatched).}
\label{fig:sets}
\end{minipage}
\end{figure}

Recall that $K_{2y} \in \Any$ (with $f_{y,N}$-norms bounded independently of $y$) and $q_x \in \AA_x$ (with $f_{x,N}$-norms bounded independently of $x$). From \eqref{eq:1d} with $N = 9$, we have that for every $y \in \Z^2$:
\begin{equations}\label{eq:1g}
    \big\| [Q_X,K_{2y}]\big\| \leq \sum_{x \in X} \big\|[q_x,K_{2y}] \big\| \leq C \sum_{x \in X} \lr{x-y}^{-9} \leq C \lr{\dist(y,X)}^{-7}.
\end{equations}
By noting that $Q_X=Q-Q_{X^c}$ and that $K_{2y}$ is $Q$-invariant, we also deduce that
\begin{equations}\label{eq:1h}
    \big\| [Q_X,K_{2y}] \big\| = \big\|[Q_{X^c},K_{2y}]\big\| \leq  C \lr{\dist(y,X^c)}^{-7}.
\end{equations}
Taking the minimum of \eqref{eq:1g} and \eqref{eq:1h} yields
\begin{equation}\label{eq:1i}
    \big\| [Q_X,K_{2y}] \big\| \leq  C \lr{\dist(y,\p X)}^{-7}.
\end{equation}
Recalling that $K_{2y} = 0$ unless $|y_2| \leq 1$ (see item (c) in \Cref{sec:hallcond}), we obtain from \eqref{eq:1i}:
\begin{equation}\label{eq:1j}
    \bigg| \sum_{y_1 > 0} \w\big([Q_X,K_{2y}]\big) \bigg| \leq C \sum_{\substack{|y_2| \leq 1 \\ y_1 > 0}} \lr{\dist(y,\p X)}^{-7} = O(R^{-1}).
\end{equation}

Therefore, plugging \eqref{eq:1j} in \eqref{eq:1f}, then splitting $Q_X = Q_R + Q_{X'}$ -- with $Q_R$ the charge on $B_R(0)$ -- produces
\begin{equation}
    c(\w) = \sum_{y_1 \leq 0} \w\big([Q_X,K_{2y}]\big) + O(R^{-1}) = \sum_{y_1 \leq 0} \w\big([Q_R,K_{2y}]\big) + \sum_{y_1 \leq 0} \w\big([Q_{X'},K_{2y}]\big) + O(R^{-1}).
\end{equation}
We control the second sum again using \eqref{eq:1i} (with $X'$ in place of $X$):
\begin{equation}
    \bigg| \sum_{y_1 \leq 0} \w\big([Q_{X'},K_{2y}]\big) \bigg| \leq C \sum_{\substack{|y_2| \leq 1 \\ y_1 \leq 0}} \lr{\dist(y,\p X')}^{-7} = O(R^{-7}).
\end{equation}
Therefore, with $K_2^-$ understood as a chain:
\begin{equation}\label{eq:cR}
    c(\w) = \sum_{y_1 \leq 0} \w\big([Q_R,K_{2y}]\big) + O(R^{-1}) = -\w\big([K_2^-,Q_R]\big) + O(R^{-1}), \qquad K_2^- = \sum_{y_1 \leq 0} K_{2y}.
\end{equation}

\begin{figure}[t]
\centering
\includegraphics{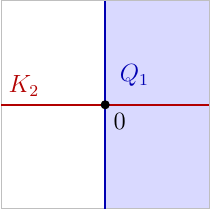}
\hspace{1cm}
\includegraphics{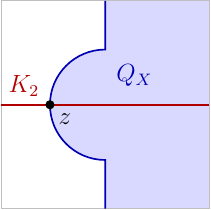}
\hspace{1cm}
\includegraphics{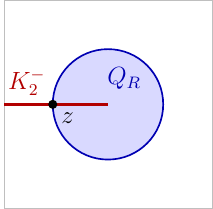}
\caption{Left: in the formula $c(\w)=\sum_y\w([Q_1,K_{2y}])$ of \Cref{prop:c}, the boundary of $\{x_1>0\}$ (blue) meets the support of $K_2$ (red) only near $0$. Middle: replacing $Q_1$ by $Q_X$ moves this intersection to $z=(-R,0)$, without affecting $c(\w)$. Right: near $z$, $K_2$ coincides with $K_2^-$ and $Q_X$ coincides with $Q_R$, so that $c(\w) \sim \w([Q_R,K_2^-])$.}
\label{fig:step1}
\end{figure}

\textbf{2.} Let
\begin{equation}
    \psi\defeq\omega\circ\tau_{2\pi}^{Q_2+K_2^-}.
\end{equation}
The automorphisms $\tau_t^{Q_2+K_2^-}$ preserve $Q$, and $\w$ is pure (as a gapped ground state of $H$). Therefore $\psi$ is pure and $Q$-invariant. Since $Q_R$ is local and $[Q_2,Q_R]=0$,
\begin{align}
    \psi(Q_R)-\omega(Q_R) & =\int_0^{2\pi}\frac{d}{dt}\,\omega \circ \tau_t^{Q_2+K_2^-}(Q_R)\,dt \\
    & = i\int_0^{2\pi} \omega \circ \tau_t^{Q_2+K_2^-}\big([Q_2+K_2^-,Q_R]\big)\,dt \\
    & = i\int_0^{2\pi} \omega \circ \tau_t^{Q_2+K_2^-}\big([K_2^-,Q_R]\big)\,dt. \label{eq:duhamel}
\end{align}

Morally,  $[K_2^-,Q_R] \in \Anz$ is supported near $z =(-R,0)$; and near $z$, the chain $Q_2+K_2^-$ coincides with $\tQ_2$. Therefore, the integrand in \eqref{eq:duhamel} satisfies 
\begin{equation}\label{eq:2moral}
   \omega \circ \tau_t^{Q_2+K_2^-}\big([K_2^-,Q_R]\big) = \omega \circ \tau_t^{\tQ_2}\big([K_2^-,Q_R]\big) + O(R^{-1}), \qquad t \in [0,2\pi].
\end{equation}
Because $\w$ is $\tQ_2$-invariant, the right-hand side of \eqref{eq:2moral} is actually independent of $t$, and equal to $-c(\w) + O(R^{-1})$ by \eqref{eq:cR}.  Therefore, plugging this in \eqref{eq:duhamel} will show that
\begin{equation}\label{eq:charge}
    \psi(Q_R)-\omega(Q_R) \rar -2\pi i\, c(\w) .
\end{equation}

Let us expand the mathematical details. First, we bound $f_{z,5}([K_2^-,Q_R])$. From \eqref{eq:1i} (applied to $B_R(0)$ instead of $X$, which does not change anything), for $|y_2| \leq 1$ and $y_1 \leq 0$,
\begin{equation}
   \|  [K_{2y},Q_R] \| \leq C \lr{\dist(y,\p B_R(0))}^{-7} \leq C \lr{y-z}^{-7}.
\end{equation}
This bound extends to the cases $|y_2| > 1$ or $y_1>0$ because in such situations $K^-_{2y}$ vanishes. Because $K_{2y} \in \Any$ (uniformly in $y$), for any $\rho$ we can find $B_{y}$ supported in $B_\rho(y)$ such that
\begin{equation}
    \| K_{2y} - B_{y} \| \leq C \rho^{-7}.
\end{equation}
Because each charge $q_w$ acts only at $w$, the operator
\begin{equation}
    A = \sum_{\substack{|y-z| \leq \rho \\ y_1 \leq 0}} A_y, \qquad A_y \defeq [B_{y},Q_R]
\end{equation}
is supported in $B_{2\rho}(z)$. Moreover,
\begin{align}
    \| [K_2^-,Q_R] - A \| & \leq \sum_{\substack{|y-z| > \rho \\ y_1 \leq 0}} \|  [K_{2y},Q_R] \| + \sum_{\substack{|y-z| \leq \rho \\ y_1 \leq 0}} \|  [K_{2y},Q_R] - A_{y} \|
    \\
    & \leq \sum_{\substack{|y-z| > \rho \\ y_1 \leq 0}} C \lr{y-z}^{-7} + R^2 \sum_{\substack{|y-z| \leq \rho \\ y_1 \leq 0}} C \rho^{-7} \leq C R^2 \rho^{-5}.
\end{align}
It follows that $f_{z,5}([K_2^-,Q_R]) \leq C R^2$.

We now note that the chains $\tQ_2 = Q_2 +K_2$ and $Q_2+K_2^-$ coincide on $\{x_1 \leq 0\}$ by definition of $K_2^-$. Therefore, by \Cref{lem:dynapprox} (with $N=5$), we have for $t \in [0,2\pi]$:
\begin{equation}
    \left\| \tau_t^{Q_2+K_2^-}\big([K_2^-,Q_R]\big) - \tau_t^{\tQ_2}\big([K_2^-,Q_R]\big) \right\| \leq C \dist(z,\{ x_1 > 0\})^{-3} \cdot f_{z,5}([K_2^-,Q_R]) = O(R^{-1}).
\end{equation}
This justifies \eqref{eq:2moral}. We next obtain that for $t \in [0,2\pi]$:
\begin{align}
    \omega \circ \tau_t^{Q_2+K_2^-}\big([K_2^-,Q_R]\big) & =\omega \circ \tau_t^{\tQ_2} \big([K_2^-,Q_R]\big) + O(R^{-1}) \\
    & =\omega\big([K_2^-,Q_R]\big) + O(R^{-1}) = -c(\w) + O(R^{-1}). \label{eq:1a}
\end{align}
Inserting this into \eqref{eq:duhamel}, and integrating over $[0,2\pi]$, we conclude with \eqref{eq:charge}.

\textbf{3.} We now show that the quantum states $\psi$ and $\w$ locally agree in the bulk (see \Cref{def:agree}). Fix $r,N,x$; let $A$ be an observable supported in $B_r(x)$; without loss of generality, $|x| \geq 2$ and $\| A \| \leq 1$. We distinguish two cases: (a) $x_1 < 0$ versus (b) $x_1 \geq 0$:

\begin{itemize}
\item In case (a), we note that the chains $\tQ_2$ and $Q_2+K_2^-$ differ only on the set
\begin{equation}
    \DD_+ = \{ |y_2| \leq 1, \ y_1 > 0\}.
\end{equation}
The distance between $x$ and $\DD_+$ is at least $|x|-1 \geq |x|/2$. 
Therefore, by \Cref{lem:dynapprox} (applied to $N+2$ instead of $N$),
\begin{equation}
    \big\| \tau_{2\pi}^{Q_2+K_2^-}(A) - \tau_{2\pi}^{\tQ_2}(A)\big\| \leq C_N \dist(x, \DD_+ )^{-N} f_{x,N+2}(A) \leq C_N \lr{r}^{N+2} |x|^{-N}.
\end{equation}
Because $\w$ is $\tQ_2$-invariant, it follows that 
\begin{equation}
    \psi(A) = \w \circ \tau_{2\pi}^{Q_2+K_2^-}(A) = \w \circ \tau_{2\pi}^{\tQ_2}(A) + O(|x|^{-N}) = \w (A) + O(|x|^{-N}).
\end{equation}
\item In case (b), we note that the chains $Q_2$ and $Q_2+K_2^-$ differ only on the set
\begin{equation}
   \DD_- = \{ |y_2| \leq 1, \ y_1 \leq 0\}.
\end{equation}
The distance between $x$ and $\DD_-$ is at least $|x|-1 \geq |x|/2$. 
Therefore, by \Cref{lem:dynapprox},
\begin{equation}
    \big\| \tau_{2\pi}^{Q_2+K_2^-}(A) - \tau_{2\pi}^{Q_2}(A)\big\| \leq C_N \dist(x, \DD_- )^{-N} f_{x,N+2}(A) \leq C_N \lr{r}^{N+2} |x|^{-N}.
\end{equation}
Because $Q_2$ has integer spectrum, it follows that 
\begin{equation}
    \psi(A) = \w \circ \tau_{2\pi}^{Q_2+K_2^-}(A) = \w \circ \tau_{2\pi}^{Q_2}(A) + O(|x|^{-N}) = \w (A) + O(|x|^{-N}).
\end{equation}
\end{itemize}
In either case, we conclude that 
\begin{equation}\label{eq:psiagree}
    \psi(A) = \w (A) + O(|x|^{-N})
\end{equation}
This means that $\psi$ agrees with $\omega$ far from $0$. Since $\omega$ has no anyons (see \Cref{def:anyons}), $\psi=\omega\circ\Ad_U$ for some unitary $U \in \Al$. \Cref{thm:index} then yields
\begin{equation}\label{eq:1c}
    \w(U[Q,U^*]) \in \Z.
\end{equation}

\begin{figure}[t]
\centering
\includegraphics{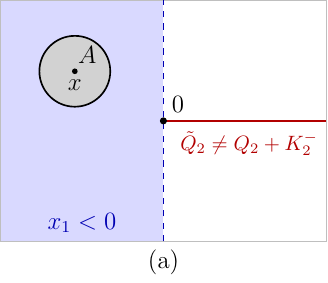}
\hspace{1cm}
\includegraphics{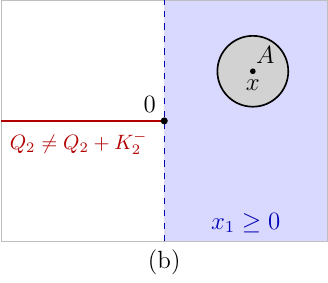}
\caption{(a) If $x_1<0$, $x$ is $\sim |x|$ away from where $\tQ_2$ and $Q_2+K_2^-$ differ. (b) If $x_1\geq0$, $x$ is $\sim |x|$ away from where $Q_2$ and $Q_2+K_2^-$ differ.}
\label{fig:step3}
\end{figure}

\textbf{4.} Since $\psi=\omega\circ\Ad_U$ and $U \in \Al$,
\begin{equation}
    \psi(Q_R)-\omega(Q_R)=\omega\big(UQ_RU^*-Q_R\big)=\omega\big(U[Q_R,U^*]\big) \rar \omega\big(U[Q,U^*]\big) \in \Z.
\end{equation}
By \eqref{eq:charge}, we conclude that $2\pi i\,c(\w)\in\Z$. This completes the proof.
\end{proof}

\section{Fractional Hall conductance}\label{sec:fractional}

In this section we adapt the arguments of \Cref{sec:integer} to a ground state $\w$ with finite anyonic type. This proves \Cref{thm:fractional}: for such states, $c(\w)$ is in $\Q/2\pi i$. 

\begin{proof}[Proof of \Cref{thm:fractional}] \textbf{1.} Introduce the quantum states 
    \begin{equation}
        \psi_n \defeq \omega\circ\tau_{2\pi n}^{Q_2+K_2^-}, \qquad n \in \N,
    \end{equation}
    with $K_2^-$ the chain defined in \eqref{eq:cR}. Because the automorphisms $\tau_t^{Q_2+K_2^-}$ preserve $Q$, and $\w$ is pure and $Q$-invariant, the quantum states $\psi_n$ are also pure and $Q$-invariant. The bound \eqref{eq:psiagree} from Step 3 of the proof of \Cref{thm:main}, applied to time $2\pi n$ instead of $2\pi$ (with no change in the proof), shows that for every $n$, $\psi_n \in \EE(\w)$, i.e. it agrees locally with $\w$ in the bulk in the sense of \Cref{def:agree}.

\textbf{2.} Under our assumption, $\EE(\w)/{\sim}$ has $p(\w) < \infty$ elements (see \Cref{def:anyons}). So two distinct states among $\psi_0,\dots,\psi_{p(\w)}$ are equivalent: $\psi_{n+\ell}=\psi_n\circ\Ad_W$ for some integers $n \geq 0$, $\ell \geq 1$, and some unitary $W \in \Al$. We rewrite this identity as
\begin{equation}
    \w \circ \tau_{2\pi(n+\ell)}^{Q_2+K_2^-} = \w \circ \tau_{2\pi n}^{Q_2+K_2^-} \circ \Ad_W.
\end{equation}
We compose both sides on the right with $\tau_{-2\pi n}^{Q_2+K_2^-}$ to obtain:
\begin{equation}\label{eq:lflux}
    \psi_\ell = \omega\circ\tau_{2\pi\ell}^{Q_2+K_2^-} = \omega \circ \Ad_U, \qquad U \defeq \tau_{2\pi n}^{Q_2+K_2^-}(W).
\end{equation}
The observable $U$ is unitary. By the Lieb--Robinson bound \eqref{eq:LRshort}, $\tau_{2\pi n}^{Q_2+K_2^-}$ maps $\Al$ to itself, so $U \in \Al$. Since $\w$ and $\psi_\ell$ are pure and $Q$-invariant, \Cref{thm:index} gives $\w(U[Q,U^*]) \in \Z$.

\textbf{3.} As in Step 4 in the proof of \Cref{thm:main}, since $U \in \Al$,
\begin{equation}\label{eq:chargeU}
    \psi_\ell(Q_R) - \w(Q_R) = \w(U Q_R U^* - Q_R) = \w(U[Q_R,U^*]) \rar \w(U[Q,U^*]) \in \Z
\end{equation}
But following Step 2 in the proof of \Cref{thm:main} -- integrating \eqref{eq:duhamel} over $[0,2\pi\ell]$ instead of $[0,2\pi]$, and using \eqref{eq:1a} -- we obtain:
\begin{align}
    \psi_\ell(Q_R)-\omega(Q_R) & =\int_0^{2\pi\ell}\frac{d}{dt}\,\omega \circ \tau_t^{Q_2+K_2^-}(Q_R)\,dt 
    \\
    & = i\int_0^{2\pi\ell} \omega \circ \tau_t^{Q_2+K_2^-}\big([K_2^-,Q_R]\big)\,dt \\
    & = i\int_0^{2\pi\ell} \omega\big([K_2^-,Q_R]\big)\,dt +O(R^{-1}) \rar -2\pi i\,\ell\, c(\w). \label{eq:chargel}
\end{align}
Grouping \eqref{eq:chargeU} and \eqref{eq:chargel} yields $2\pi i\,\ell\, c(\w) \in \Z$. This completes the proof.
\end{proof}

\end{document}